# Thermal dependence suppression and enhancement with dispersive Dallenbach and Berreman modes in ultrathin suspended membranes

F. J. Alfaro-Mozaz[1], David Navajas[1], Angel Ortega-Gomez[1], and Iñigo Liberal[1*]

*[1]Department of Electrical, Electronic and Communications Engineering, Institute of Smart Cities (ISC), Public University of Navarre (UPNA), 31006 Pamplona, Spain *inigo.liberal@unavarra.es*

## Abstract

The control of thermal sensitivity, whether suppressed or enhanced, is a key capability in thermal photonics. Here, we demonstrate that suspended, directly metallized, silicon carbide nanomembranes support dispersive Dallenbach and Berreman modes with suppressed and enhanced thermal dependence, respectively. Material dispersion empowers Dallenbach modes with a high refractive index, a high quality factor and an ultra-flat dispersion profile. Material dispersion also benefits thermal stability, an effect that can be explained via nonlinear permittivity trajectories. For the Berreman modes, material dispersion similarly increases the quality factor and flattens the dispersion profile, while exhibiting enhanced thermal modulation capabilities. The combination of temperature dependence suppression and enhancement within a suspended nanomembrane with low thermal mass provides an attractive platform for thermal modulation, nonreciprocal and nonlinear devices as well as spatiotemporal metamaterials in the long-wavelength infrared band.

## Introduction

Shaping the absorption and/or thermal emission spectrum of photonic nanostructures enables thermophotovoltaic energy conversion[1–3], passive radiative cooling[4,5], and wavelength-selective infrared sources for molecular sensing[6–8]. Controlling the temperature dependence of these optical responses is equally important. Spectrally stable emitters can maintain wavelength selectivity over broad operating temperature ranges, enabling temperature-controlled output power[9], while preserving spectral matching with molecular absorption bands[7] or photovoltaic cells[10]. Conversely, strongly temperature-dependent optical responses enable active thermal modulation and reconfigurability[11], with applications ranging from thermal camouflage[12,13] and adaptive radiative cooling[14,15] to optical phase shifters and modulators[16], reconfigurable metasurfaces with wavefront[17–19], spectral[20], polarization[21] and nonlinearity[22] control, as well as optical bistability[23], tunable lasers[24] and quantum light sources[25], just to name a few. Achieving controlled thermal sensitivity, whether suppressed or enhanced, is therefore a desirable capability in thermal photonics.

Suspended nanomembranes present distinct technological advantages for thermal photonics. They combine low thermal mass and restricted conductive heat leakage, thus reducing the power needed to reach and maintain a given temperature[6,26]. The absence of a substrate also provides low effective mass and low mechanical dissipation, and therefore suspended membranes are particularly suitable for optomechanics[27,28]. Furthermore, both membrane surfaces are optically accessible, hence supporting separate excitation paths for photothermal modulation[29] or optomechanical coupling[27,28], as well as separate readout paths for microscopy, thermometry and acoustic or photothermal measurements[26,30–37].

Among material candidates, silicon carbide (SiC) is a particularly attractive material for thermal photonics in suspended membranes as it combines high-quality mid-infrared resonances[38–46] (arising from surface phonon polaritons, localized SPhPs, and epsilon-near-zero (ENZ) responses); excellent thermal properties[47,48] (high conductivity, high thermal stability, low thermal expansion); and exceptional mechanical properties[49] (high stiffness, hardness, and strength). SiC nanomembranes have already enabled gigahertz optomechanics[50], confined phonon-polariton propagation and wavefront control[30,51], angularly robust resonances in patterned structures[26] and narrowband, directional thermal emission in planar cavities[52].

Here, we demonstrate that a directly metallized, unpatterned, ultrathin SiC membrane simultaneously exhibits thermal modulation suppression and enhancement with dispersive Dallenbach and Berreman modes, respectively (see Fig. 1). Upon heating, the Dallenbach mode retains high peak absorptance, whereas the Berreman mode exhibits enhanced thermal modulation. We show that material dispersion plays a critical role in shaping the quality factor, angular dispersion, and thermal response of optical modes. The result is an unpatterned suspended membrane supporting high-quality optical modes with simultaneous thermal stability and modulation capabilities.

Specifically, Dallenbach modes are lossy cavity resonances of a dielectric film backed by a metallic reflector[45,53]. In essence, Dallenbach modes are half-length Fabry-Perot resonators, which harness the 180° phase shift of a metallic reflector to construct the full resonance. Dallenbach modes were historically developed within the context of microwave absorbers[54,55], but they have also been investigated in thermal photonics, for example, to combine high solar absorption with suppressed thermal emission[53]. Berreman modes are leaky modes in thin films pinned to the epsilon-near-zero (ENZ) frequency[56,57]. Berreman modes couple to p-polarized light and are characterized by an ultra-flat dispersion profile and strong and highly confined longitudinal fields. Thus, Berreman modes enhance light-matter interactions, including strong coupling[58] and nonlinear response[58–61]. Recently, Berreman modes have been instrumental in realizing nonperturbative nonlinearities that are the basis of spatiotemporal metamaterials and synthetic motion[62–64], as well as the first demonstrations of nonreciprocal thermal emission[65,66].

# Results

**High-$Q$ Dallenbach and Berreman modes in suspended membranes** - We first examine the optical response of bare SiC nanomembranes suspended in air (see Fig. 2(a,c,d)). Within the wavelengths of interest, the permittivity of SiC can be modelled with a single Lorentzian line[39]

$$\varepsilon_{\text{SiC}}(\omega) = \varepsilon_\infty \frac{\omega^2 - \omega_{\text{LO}}^2 + i\omega\omega_c}{\omega^2 - \omega_{\text{TO}}^2 + i\omega\omega_c} \tag{1}$$

with transverse optical (TO) phonon frequency $\omega_{\text{TO}} = \frac{2\pi c}{\lambda_{\text{TO}}}$ with $\lambda_{\text{TO}} = 12.55\ \mu\text{m}$, and longitudinal optical (LO) phonon frequency $\omega_{\text{LO}} = \frac{2\pi c}{\lambda_{\text{LO}}}$ with $\lambda_{\text{LO}} = 10.30\ \mu\text{m}$ [51]. Damping is reported in wavenumber units as $\gamma = \frac{\omega_c}{2\pi c}$, with a value of $6.6\ \text{cm}^{-1}$. $\varepsilon_\infty = 6.6$ accounts for high-frequency electronic transitions. As depicted in Fig. 2(a), the permittivity is characterized by a pole near the TO wavelength, and an epsilon-near-zero (ENZ) crossing at the LO wavelength.

We investigate membranes with nominal thicknesses of 100, 200, and 500 nm, corresponding to subwavelength thicknesses of $0.008\lambda_{\text{TO}}$, $0.016\lambda_{\text{TO}}$ and $0.04\lambda_{\text{TO}}$, respectively. Figure 2(c) shows the measured room-temperature normalized reflectance, and Fig. 2(d) shows the calculated absolute unpolarized reflectance at 14°. The normalization is described in Section 1.2 of the Supporting Information. For the 100 nm membrane, the reflection band is concentrated around the TO wavelength, as deeply subwavelength membranes only weakly interact with MIR radiation, except near the high permittivity values around the TO wavelength. For the 200 nm membrane, the reflectance band broadens and exhibits a small dip near the TO wavelength. For the 500 nm membrane, the reflectance band further broadens and exhibits a clear reflectance minimum beyond the TO wavelength, at 12.7 μm, with an experimental quality factor $Q \approx 54$ and a relative dip contrast of 25.9%. The calculations reproduce this feature at 12.685 μm, yielding $Q \approx 100$ and a relative dip contrast of approximately 36%. This feature is consistent with a Fabry-Perot (FP) resonance of the suspended membrane, whose optical thickness approaches half a wavelength in this region of large positive permittivity. In fact, the SiC model predicts a permittivity of $\varepsilon_{SiC} \approx 128 + 42i$ at 12.70 μm. At the calculated minimum, $\mathrm{Re}(n)d/\lambda$ is approximately 0.47 (Supporting Information, Section 2). In conclusion, suspended SiC membranes provide access to high refractive indices arising from strong phonon dispersion on the longer-wavelength side of the TO resonance, resulting in observable high-$Q$ FP resonances in subwavelength membranes ($500 \text{ nm} = 0.0394\,\lambda$ at $\lambda = 12.70$ μm).

Next, an optically opaque aluminum (Al) reflector is evaporated directly onto one face of the released membranes (see Methods), leaving the complete SiC/Al bilayer suspended and laterally unpatterned (Fig. 2(e)). The reflector suppresses transmission without introducing a supporting substrate or an air spacer, so that the bilayer absorptance is given by $A = 1 - R$. The resulting spectra exhibit two reflectance minima with distinct thickness dependence (Fig. 2(e,f)). The minima on the long-wavelength side of the TO resonance correspond to Dallenbach modes (i.e., lossy FP resonances in a layer with positive permittivity backed by a metallic mirror[54,55]), while the minima near the LO wavelength correspond to Berreman modes (i.e., leaky modes pinned to the ENZ wavelength with strong longitudinal fields and ultra-flat dispersion[56,57]).

The Dallenbach resonance shifts towards longer wavelengths (smaller permittivities) with increasing thickness, reaching approximately 13.2 μm in the 500 nm sample. The minimum normalized reflectance decreases with increasing film thickness, reaching $R_{norm} \approx 0.025$ for the 500 nm sample, consistent with near-unity absorption. The theoretical model recovers both predictions. At 13.2 μm, the predicted $\mathrm{Re}(\varepsilon_{SiC}) \approx 40$ gives a refractive index of approximately 6.3. The corresponding optical thickness $\mathrm{Re}(n)d \approx 0.24\lambda \approx 3.15$ μm is consistent with a Dallenbach resonance, within a physical thickness of only $\lambda/26$. The quality factor $Q$ of the 500 nm sample at near-unity absorption is approximately 27.57 (experiment) and 28.52 (theory). Such high $Q$ arises from both the high index values and the strong dispersion near the TO wavelength. Specifically, the $Q$ of a high-index dispersionless Dallenbach absorber can be approximated by $Q = \frac{\pi}{8}n$ (see Supplementary Material). This simple equation illustrates the $Q$ scaling with the permittivity, but would only predict a quality factor of $Q = 2.52$, in agreement with numerical estimations for equivalent nondispersive materials (see Fig. 2(g)). By contrast, the $Q$ for a dispersive Dallenbach absorber can be approximated by $Q = \frac{\pi}{8}n_g$, predicting $Q \approx 23.02$, in reasonable agreement with the experimentally extracted value of $Q = 27.57$, and highlighting the critical role of material dispersion in Dallenbach modes in suspended SiC membranes.

The Berreman mode remains near 10.3 μm in all samples, close to the longitudinal-optical (LO) zero crossing of the SiC permittivity. The peak depth increases along with the film thickness, achieving a value of 0.172 for the 500 nm sample under unpolarized illumination, in agreement with the theory. Additional calculations show that this peak corresponds to a peak absorptance of 0.407 for TM-polarized light (see Supplementary Material). For the 500 nm sample, the unpolarized experimental spectrum yields a spectral quality factor of $Q \approx 92.63$, compared with $Q \approx 133.23$ in the calculations. Such high $Q$ values are superior to those observed in doped semiconductors[65,66], and comparable to those in other polar materials over substrates[71–73]. Numerical calculations show that the Berreman spectral quality factor remains approximately 133 when the Drude damping of Al is reduced from 0.30 eV to zero (see Supporting Information, Section 4.2 and Fig. S7), indicating that mirror losses are not the dominant limitation under the conditions studied. The high $Q$ primarily stems from the relatively low-loss ENZ response ($\varepsilon_{SiC} = 0.008 + 0.137i$) of SiC membranes and further benefits from dispersion engineering. Both a large $\varepsilon_\infty$ and a small TO–LO splitting contribute to an enhanced $Q$. For comparison, a Drude model with the same complex permittivity at the ENZ crossing would result in a quality factor of approximately 48.15 instead of $Q \approx 133.23$ (see Fig. 2(h)).

Field distributions as a function of frequency and film thickness are reported in Fig. 2(b), contrasting the difference between both modes. The calculated maps show strong longitudinal field enhancement at the LO/ENZ wavelength, a known property of the Berreman mode[57]. Such strong, longitudinal fields facilitate strong nonlinear responses, coupling to longitudinal phonons and other classes of light-matter interactions[59,64,74,75]. On the other hand, the Dallenbach mode exhibits a smaller enhancement distributed across the SiC layer. Therefore, the same suspended membrane combines two high-$Q$ modes of very different nature, a Berreman mode tied to the LO phonon wavelength featuring strong longitudinal fields, and a Dallenbach mode whose wavelength can be tuned through the SiC thickness, featuring comparatively weaker and more transverse fields.

**Ultra-flat angular dispersion –** Both Dallenbach and Berreman modes in metallized SiC suspended membranes exhibit ultra-flat angular dispersion profiles. In order to assess spectral stability under oblique illumination, we examine the angular response of the 500 nm SiC/Al bilayer, which exhibits the near-unity Dallenbach absorption in the thickness series. Experimental (normalized) and analytically calculated (absolute) reflectance maps resolve both resonances over incidence angles from 15° to 79° (Fig. 3(a,b)). The Dallenbach minimum remains near 13.2 μm, with a maximum excursion below 0.1 μm between 15° and 75° (Fig. 3(c)). Relative to each curve’s resonance wavelength at 15°, the maximum excursion is 33.7 nm in the experiment, 5.2 nm in the dispersive SiC calculation, and 98 nm in the non-dispersive control calculation (Supporting Information, Section 3.3). The high angular stability of the Dallenbach mode is a feature associated with both its high refractive index and material dispersion. Following Snell’s law $n_i \sin\theta_i = n_r \sin\theta_r$, a high refractive index minimizes the changes in the refracted angle $\theta_r$ as a function of the incident angle $\theta_i$, preserving the longitudinal wavenumber and, hence, the resonance frequency. Intuitively, a large dispersion further increases angular stability, since smaller frequency changes produce the permittivity changes needed to satisfy the angle-dependent resonance condition. Our experimental and numerical results confirm such ultra-flat dispersion. At the same time, impedance mismatch affects the Dallenbach dip, which becomes progressively shallower with increasing incidence angle, reaching a normalized reflectance minimum of $R_{norm} \approx 0.89$ at 75° (Fig. 3(a)). The measured quality factor Q decreases from 25.1 at 15° to 13.4 at 75°, while the calculated $Q$ decreases from 28.52 at 14° to 25.00 at 75° (Fig. S1(c)).

An ultra-flat angular dispersion profile is an intrinsic property of the Berreman mode, which becomes more acute as the film thickness decreases[57]. Our experimental results confirm that the Berreman mode is pinned near the LO/ENZ wavelength, and only shifts toward shorter wavelengths with increasing angle, also in agreement with the theory[57]. The measured unpolarized reflectance reaches a Berreman minimum of $R_{norm} \approx 0.64$ at 45° (Fig. 3(a)). At 45°, the calculation gives approximately 0.98 TM absorptance and 0.50 unpolarized absorptance (Fig. S5(b)). From 15° to 75°, the measured Berreman Q falls from 72.5 to 29.6. The calculated $Q$ falls from 133.23 at 14° to 37.79 at 75° (Fig. S1(d)). The relative decrease in $Q$ is larger for the LO/ENZ resonance than for the Dallenbach mode (see Fig. S1(c,d) for the calculations). In addition to its intrinsic flat angular dispersion profile, the Berreman mode in suspended SiC membranes further flattens due to material dispersion. To this end, we compare the Berreman mode in SiC with that in a Drude film having the same $\varepsilon_\infty$, ENZ wavelength, and loss at ENZ. For the same film thickness and Al mirror, the angular shift between 14° and 75° is approximately three times smaller for SiC than for the Drude model (see Fig. 3(d)). Remarkably, the material dispersion is strong enough to further flatten the already weak angular dispersion of the Berreman mode.

**Temperature dependence -** We next assess the thermal stability of the Dallenbach and Berreman resonances by placing the 500 nm suspended membrane on a heating stage controlling the temperature from 22 to 500 °C (see Methods). Despite being a high-Q dispersive dielectric resonance on a subwavelength membrane, the Dallenbach resonance is remarkably robust against temperature variations. It retains near-unity absorption, with a normalized reflectance dip depth of 0.965 at 22 °C and 0.966 at 500 °C (Fig. 4(a,e)). Its quality factor only linearly decreases from approximately 27.2 to 22.4 (Fig. 4(g)), and its resonance wavelength redshifts by 0.158 μm, less than the linewidth (Fig. 4(c)). By contrast, the Berreman mode undergoes a substantially stronger change: its local dip depth $\Delta R_{\mathrm{norm}}$, measured relative to the surrounding reflectance background, falls from approximately 0.170 to 0.045 (Fig. 4(f)), and its quality factor nonlinearly decreases from 91.0 to 28.9 (Fig. 4(h)). The resonance wavelength exhibits no appreciable shifts (−5.5 nm between 22 and 500 °C, Fig. 4(d)). These measurements reveal different thermal sensitivities within the same membrane: the Dallenbach feature retains a high absorptance and quality factor, whereas the Berreman resonance progressively loses contrast and broadens.

Increasing temperature stimulates phonon–phonon scattering in SiC, shortening optical-phonon lifetimes and increasing damping[76,77]. We test whether this accounts for the measured spectral changes by increasing the SiC damping parameter $\gamma$ from 6.6 to 13.2 $\mathrm{cm}^{-1}$ in the reflectance calculations (Fig. 4(b)). Temperature and the model loss factor $s = \gamma/\gamma_0$ are independent axes in Fig. 4(c–h) (Supporting Information, Section 5.1). In the calculation, the Dallenbach dip stays deep (Fig. 4(b,e)), and $Q$ gradually decreases from 28.52 to 23.62 (Fig. 4(g)). Such agreement supports increased phonon damping as a plausible origin of the contrasting thermal responses. The low absolute reflectance in Fig. 4(b) indicates that impedance matching[78] is approximately maintained as the resonance broadens. The experimental Dallenbach redshift is not reproduced by varying $\gamma$ alone (Fig. 4(c)) and is consistent with TO-phonon redshifting due to thermal expansion[79], although contributions from other temperature-dependent parameters cannot be excluded. In the damping sweep, the SiC resonance wavelength changes by approximately −0.002 μm, compared with −0.126 μm for the non-dispersive control (Fig. 4(c)). The SiC dip stays deep and retains a much higher absolute $Q$ over the full modelled loss range (Fig. 4(e,g)).

The calculated Berreman feature loses contrast and broadens, reproducing the experimental trends in dip depth and $Q$ (Fig. 4(f,h)). However, the experimental data show a stronger temperature dependence than in the calculations, both in dip depth and quality factor (Fig. 4(f,h)). Between 22 and 500 °C, the measured dip depth and $Q$ decrease by 73% and 68%, respectively, compared with 46% and 45% when the SiC damping is doubled. This result suggests the possibility of additional temperature-dependent loss mechanisms. Comparison with the ENZ-matched Drude control shows a similar decrease in dip depth, although its $Q$ remains substantially lower than that of SiC (Fig. 4(f,h)). For the 500 nm SiC/Al bilayer, our calculations predict near-unity modulation under oblique p-polarized illumination (Supporting Information, Section 4.1).

**Thermal dispersion engineering –** Intuitively, one might expect that material dispersion decreases thermal robustness, since changes in $\gamma$ result in stronger permittivity changes near the resonance. However, our experiments show that the dispersive Dallenbach mode is even more robust against temperature changes than the nondispersive Dallenbach equivalent. This effect is the result of complex dispersion engineering, which can be studied via the permittivity trajectories as a function of temperature. We have identified two main dispersion engineering mechanisms: sublinear permittivity changes and compression of permittivity trajectories.

(i) Sublinear permittivity changes: We use a simple toy material model to illustrate the impact of temperature in different wavelength windows. To model a dielectric response that is both causal and approximately dispersionless over the frequency range of interest, we use a sum of Lorentz oscillators with resonance frequencies well above that range:

$$\varepsilon(\omega) = 1 + \sum_{n} \frac{f_n}{\omega_{0n}^2 - \omega^2 - i\omega\omega_{cn}} \tag{2}$$

This simple toy model assumes that the permittivity can be described as the sum of the contributions of high-frequency resonances with frequency $\omega_{0n}$, damping rate $\omega_{cn}$, and coupling strength $f_n$. At sufficiently low frequencies, $\omega \ll \omega_{0n}$, and for weak damping, its leading low-frequency approximation is

$$\varepsilon(\omega) \approx 1 + \sum_n \frac{f_n}{\omega_{0n}^2} + i\omega \sum_n \frac{f_n}{\omega_{0n}^4} \omega_{\mathrm{cn}} \tag{3}$$

The dominant temperature-dependent effect is an increase in the damping rates $\omega_{\mathrm{cn}}$. According to Eq. (3), the real part of the permittivity is independent of damping to first order, while the imaginary part increases linearly with the damping rates.

The MIR response of SiC can be approximated by the single Lorentzian peak given by Eq. (1). Near the TO frequency, where the Dallenbach mode takes place, we can approximate the permittivity as follows (see Eq. (S11) of the Supporting Information for the exact expression):

$$\varepsilon_{\mathrm{SiC}}(\omega) = \varepsilon_\infty + \varepsilon_\infty \frac{\omega_p^2 - \omega_0^2}{2\omega_0} \frac{\omega - \omega_0}{(\omega - \omega_0)^2 + \frac{\omega_c^2}{4}} + i\omega \frac{\omega_p^2 - \omega_0^2}{2\omega_0} \frac{\omega_{\mathrm{c}}}{(\omega - \omega_0)^2 + \frac{\omega_c^2}{4}} \tag{4}$$

The third term on the right-hand side of Eq. (4) defines the imaginary part of the permittivity. It can then be concluded that the increase in $\gamma = \frac{\omega_c}{2\pi\, c}$ with temperature results in a sublinear change in the imaginary part of the permittivity. Therefore, thanks to dispersion, changes in the imaginary part are proportionally smaller on the long-wavelength side of material resonances than in nondispersive media. In addition, the second term on the right-hand side of Eq. (4) shows that the real part of the permittivity decreases as $\gamma$ increases.

To illustrate this point, Fig. 5(a) depicts the trajectories in the $\mathrm{Re}(\varepsilon_{\mathrm{SiC}}) - \mathrm{Im}(\varepsilon_{\mathrm{SiC}})$ plane followed by the permittivity at the Dallenbach resonance wavelength as $\gamma$ changes. For reference, we show the linear trajectory representing a nondispersive dielectric with the same starting point (Supporting Information, Section 5.2). The figure confirms the asymptotic limit given by Eq. (4), *i.e.*, the permittivity follows a nonlinear trajectory, where $\mathrm{Im}(\varepsilon_{\mathrm{SiC}})$ increases sublinearly, while $\mathrm{Re}(\varepsilon_{\mathrm{SiC}})$ decreases. Comparison with the equivalent nondispersive medium shows that the nonlinear trajectory minimizes the impact of temperature on the reflectivity. In addition, the trajectory initially improves the absorptance, acting as a tuning mechanism. Therefore, material dispersion does not necessarily impair the thermal stability of Dallenbach modes and can define permittivity trajectories resulting in better performance. In fact, the numerical calculations in Fig. 5(a) suggest that the temperature range of operation could be extended beyond the one available in our experimental capabilities, particularly with the use of a mirror of a refractory material such as tungsten.

The same robustness and tuning mechanism do not occur for the Berreman mode. At the LO wavelength, the permittivity can be approximated as follows (Supporting Information, Eq. (S12)):

$$\varepsilon_{\mathrm{SiC}}(\omega_{\mathrm{LO}}) \simeq \varepsilon_\infty \left( \frac{\omega_{\mathrm{LO}}}{{\omega_{\mathrm{LO}}}^2 - {\omega_{\mathrm{TO}}}^2} \right)^2 \omega_c^2 + \mathrm{i}\varepsilon_\infty \frac{\omega_{\mathrm{LO}}}{{\omega_{\mathrm{LO}}}^2 - {\omega_{\mathrm{TO}}}^2} \omega_c \tag{5}$$

At the LO wavelength, the leading damping dependence is linear for $\varepsilon''$ and quadratic for $\varepsilon'$.

Fig. 5(b) depicts the permittivity trajectories at the LO wavelength as a function of $\gamma$. The numerical calculations validate the asymptotic limit in Eq. (5). Specifically, the Berreman lines follow quasi-linear trajectories that remain close to $\mathrm{Re}(\varepsilon) = 0$, but their displacement towards larger $\mathrm{Im}(\varepsilon)$ takes them away from the narrow region of strong absorption (Fig. 5(b)). As compared to the equivalent nondispersive medium, dispersion makes the Berreman resonance slightly underperform.

<u>(ii) Compression of permittivity trajectories:</u> While the sublinear evolution of the imaginary part explains the temperature robustness of the peak of dispersive Dallenbach resonances, one might expect that the quality factor could change or the resonance could become asymmetric due to unequal permittivity changes within a strongly dispersive band. However, the unequal wavelength dependence of the permittivity trajectories above and below the Dallenbach resonance mitigates this effect.

In order to clarify this point, Fig. 5(c) depicts the permittivity trajectories at different wavelengths below and above the Dallenbach resonance. It can be concluded from the figure that the strong nonlinear dispersion produces unequal permittivity trajectories at $\nu_0 - \Delta\nu$ and $\nu_0 + \Delta\nu$ (Fig. 5(c)). In particular, dispersion is stronger at shorter wavelengths (moving closer to the TO resonance) than at longer wavelengths (moving away from the TO resonance). Consequently, the shorter-wavelength side exhibits a larger distance between the trajectories, while the trajectories on the longer-wavelength side are compressed. However, the nonlinear character of the trajectories and their projection into the iso-absorptance ellipses compensate for this effect. At a fixed damping, comparing equal wavenumber offsets on either side of the resonance center reveals approximately symmetric cuts into the iso-absorptance lines (see dots in Fig. 5(c)). In other words, asymmetric nonlinear trajectories, asymmetric spacing between the trajectories and projections into elliptical lines compensate to produce approximately symmetric cuts in the iso-absorptance lines. As a result of this complex dispersion interplay, the quality factor and symmetry of the Dallenbach resonance are robust against temperature changes.

## Discussion

Our results demonstrate that subwavelength, directly metallized, suspended SiC membranes support high-quality Dallenbach and Berreman modes with contrasting thermal responses. Dallenbach modes benefit from material dispersion to achieve a high refractive index ($\mathrm{Re}(\epsilon_{SiC}) \approx 40, n \approx 6.3$), a high quality factor ($Q = 27.57$) and an ultra-flat dispersion profile, within a subwavelength, single-layer, lithography-free configuration. Over the entire experimental range from 22 °C to 500 °C, we show experimentally that the dispersive Dallenbach mode remains unaltered, preserving its near-unity absorption. In fact, our theoretical calculations suggest that the temperature operation regime could be extended much further. High-quality and thermally stable optical modes in a low thermal mass suspended membrane point towards applications in heat and energy management, thermal light sources and high-temperature photonics. Furthermore, dispersion-engineered Dallenbach modes also pose new opportunities for advanced dispersion engineering. Near the resonance, the large absorption provides access to non-Foster dispersion profiles, and Lorentzian lines can be modelled as negative capacitors[69]. Our results could be reinterpreted from this circuital perspective, showing that thermal modulation provides tunability of such unconventional circuit elements.

Within the same band, metallized SiC suspended membranes support high-quality Berreman modes, with demonstrated quality factors of $Q \approx 92.63$ , superior to those observed with doped semiconductors[65,66], and comparable to those of other polar materials over a substrate[71–73]. While Berreman modes intrinsically exhibit an ultra-flat dispersion profile, we find that the strong material dispersion of SiC further flattens angular dispersion. Moreover, Berreman modes exhibit unit-order thermal modulation, of interest for many applications in reconfigurable linear and nonlinear devices[9,11]. For example, theoretical reports have suggested Berreman modes for compact nonreciprocal devices[80]. Berreman modes have also facilitated the first experimental demonstrations of nonreciprocal thermal emission[65,66]. Furthermore, Berreman modes exhibit strong and nonperturbative nonlinearities[58–61], which have played an important role in recent experimental demonstrations of spatiotemporal metamaterials[62,64,81,82], where thermal effects are hypothesized to play an important role[81,83,84]. From a material perspective, SiC supports ultrafast and nonperturbative nonlinearities via optical carrier injection[85] and phonon anharmonicity[86], which can enable spatiotemporal metamaterials. Together, the thermal and nonlinear response of Berreman modes in SiC suspended membranes can thus enable thermal effects in spatiotemporal metamaterials. Indeed, thermal emission from spatiotemporal metamaterials has been predicted to provide access to Superplanckian, nonreciprocal, nonequilibrium and nontrivial photon statistics[87–91]. Therefore, high-quality and thermally tuneable Berreman modes in SiC suspended membranes provide a new platform in which to investigate thermal modulation, nonreciprocal and nonlinear devices, as well as thermal spatiotemporal metamaterials in the LWIR band.

The simultaneous combination of thermally stable Dallenbach and thermally sensitive Berreman modes poses interesting perspectives for multifunctional devices, as well as advanced readout, driving and control mechanisms in linear and nonlinear devices and spatiotemporal metamaterials. From a fundamental perspective, it poses forward-looking perspectives to investigate the interplay between optically driven nonperturbative nonlinearities[85,86], optomechanics[50], thermal modulation and thermal emission.

## Methods

**Samples and reflectance measurements.** The nominal SiC membrane thicknesses were 100, 200 and 500 nm. An optically opaque Al layer was evaporated directly onto one face of the released membranes using a Nexdep electron-beam evaporator (Angstrom Engineering) at the Public University of Navarre. The thickness series was acquired with a Bruker VERTEX 80v FTIR spectrometer with a Hyperion microscope. The angular series used a separate optical setup and sampled incidence angles from 15° to 79° in 1° steps. For the thermal series, the reflectance of the 500 nm SiC/Al membrane was measured from 22 to 500 °C with the membrane mounted on a Linkam THMS600 heating stage with a KBr window. Figure 4(a) includes 11 measured spectra and one interpolated spectrum at 30 °C.

**Optical model and spectral analysis.** We calculated the reflectance of bare and Al-backed SiC membranes using multilayer Fresnel coefficients, averaging the TE and TM power reflectances for unpolarized light. In the thermal calculations, we varied the phonon damping at fixed TO frequency. We normalized the experimental spectra as described in Section 1.2 of the Supporting Information. Section 1.3 describes how we located the reflectance minima, including the local quadratic fit for the experimental Berreman positions in Fig. 4(d). We measured dip depths relative to the local background and obtained $Q$ from the full frequency width at half the dip depth (Section 1.4). The Drude and non-dispersive spectra do not offer background windows equivalent to those used for dispersive SiC, which leads to small differences in the extracted dip depths at s = 1. In Fig. 4(e,f), we scaled each sweep to match its SiC counterpart at $s = 1$, using factors within 6.1% of unity. This common starting point makes the changes in dip depth with damping easier to compare visually.

**Acknowledgements** The authors acknowledge useful discussion with Carlos Lezaun and Miguel Beruete. The authors acknowledge support from Grant Nos. PID2022-137845NB-C21 and PID2025-175495OA-I00 funded by MICIU/AEI/10.13039/501100011033 and FEDER, EU and ERC Starting Grant No. ERC-2020-STG-948504-NZINATECH. A.O-G acknowledges financial support from the Spanish Ministry of Science, Innovation and Universities through the Beatriz Galindo Program (BG24/00055).

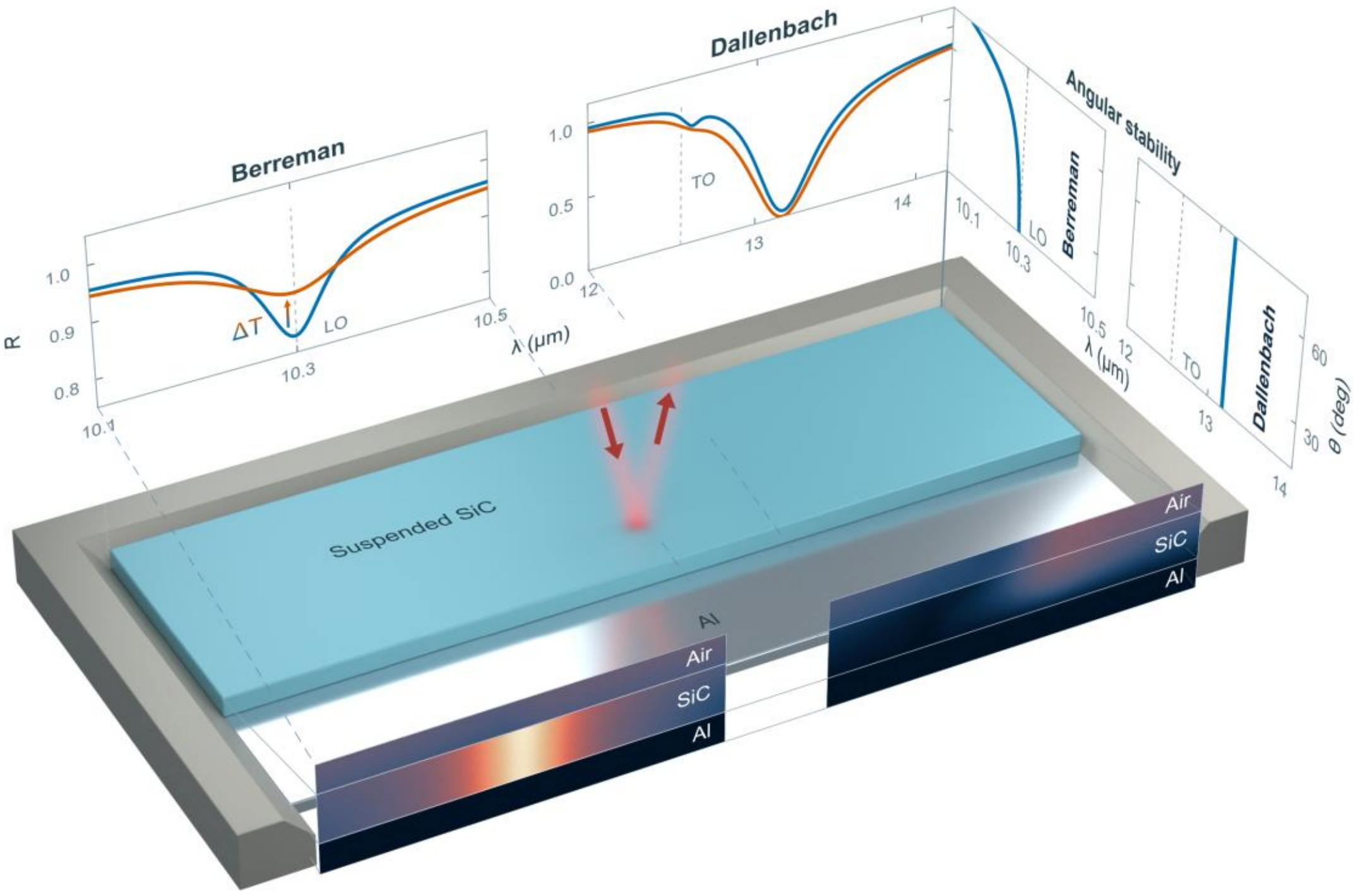

**Figure 1. Berreman and Dallenbach resonances in an Al-backed suspended SiC membrane.** The schematic shows a 500 nm SiC layer backed by Al. The reflectance plots show unpolarized R at 14° for a temperature increase $\Delta T$ (arrow), modeled by raising the SiC phonon damping from 6.6 $cm^{-1}$ (blue) to 13.2 $cm^{-1}$ (orange). The lower cross-sections map the calculated TM electric-field amplitude $|E|/|E_{inc}|$ as a function of wavelength and depth at 14° and 6.6 $cm^{-1}$, using a common color scale. The right-hand plots track the calculated reflectance minima from 14° to 75° at a phonon damping of 6.6 $cm^{-1}$. LO and TO denote longitudinal and transverse optical phonons, respectively.

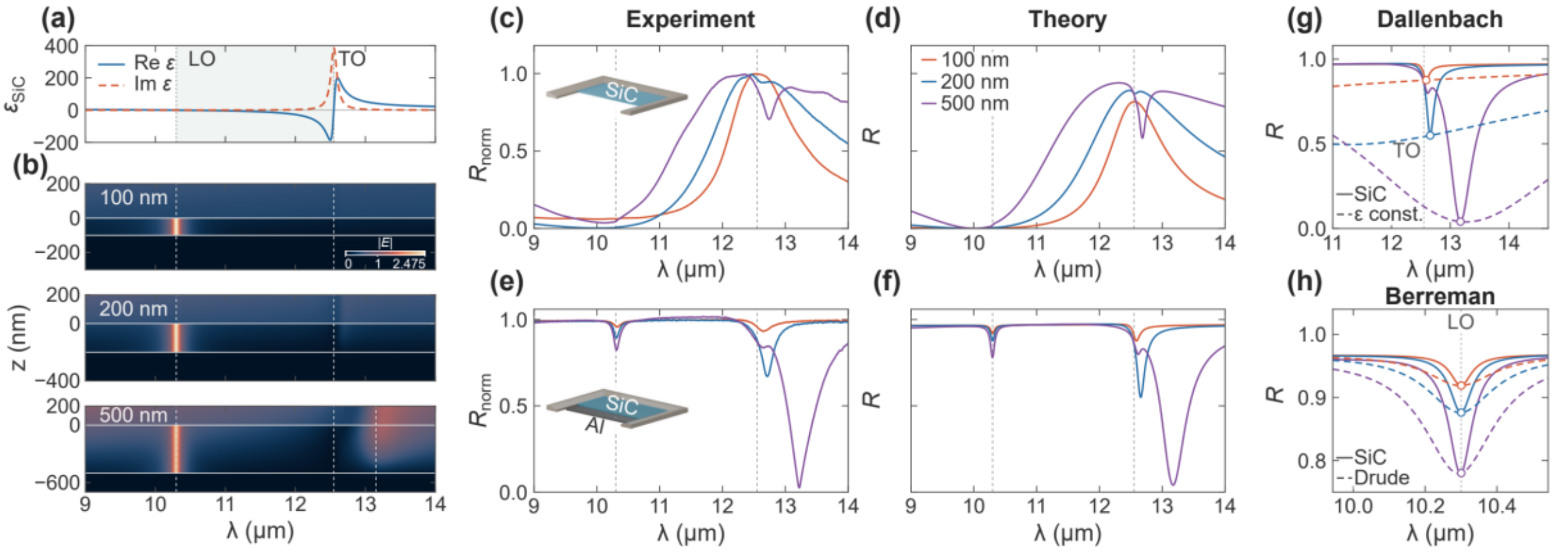

**Figure 2. Thickness dependence of the optical response of suspended SiC membranes.** (a) Real and imaginary parts of the SiC permittivity. Shading marks the Reststrahlen band between the LO and TO phonon wavelengths. (b) Calculated electric-field magnitude $|E|$ in Al-backed membranes. The inset color scale applies to all three maps. Horizontal lines delimit the SiC layer. (c,d) Measured $R_{norm}$ (see Supporting Information) and calculated R for bare membranes. (e,f) Corresponding spectra for Al-backed membranes. Colors in (c–h) identify the thicknesses listed in (d). The calculations show absolute unpolarized reflectance at 14°. (g,h) Solid traces show dispersive SiC. Dashed traces show non-dispersive SiC in (g) and SiC modeled as a Drude material in (h). Open circles mark the matching wavelengths for the Dallenbach and Berreman models, respectively. The SiC and Drude curves share the same absolute reflectance at the ENZ matching point in (h).

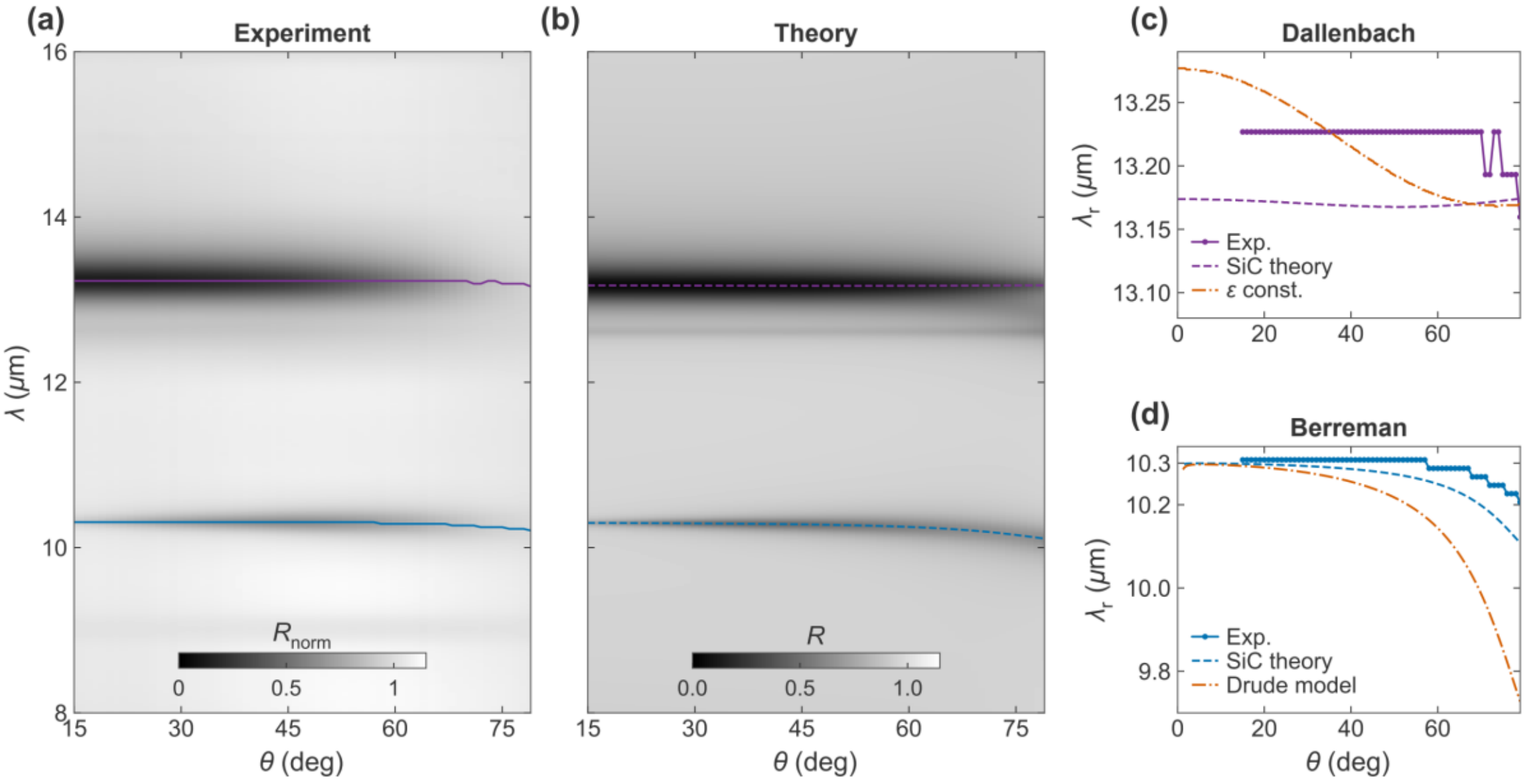

**Figure 3. Angular dispersion of the Dallenbach and Berreman resonances.** (a) Measured normalized reflectance $R_{\mathbf{norm}}$ and (b) calculated absolute reflectance R of a 500 nm SiC film on Al for incidence angles from 15° to 79°. Solid and dashed lines mark the measured and calculated resonance wavelengths, respectively. (c,d) Resonance wavelengths $\lambda_r$ from measurements and the dispersive SiC model. For comparison, (c) shows the Dallenbach resonance of non-dispersive SiC and (d) the Berreman resonance of SiC modeled as a Drude material. In (c,d), the calculated branches extend toward normal incidence for visualization.

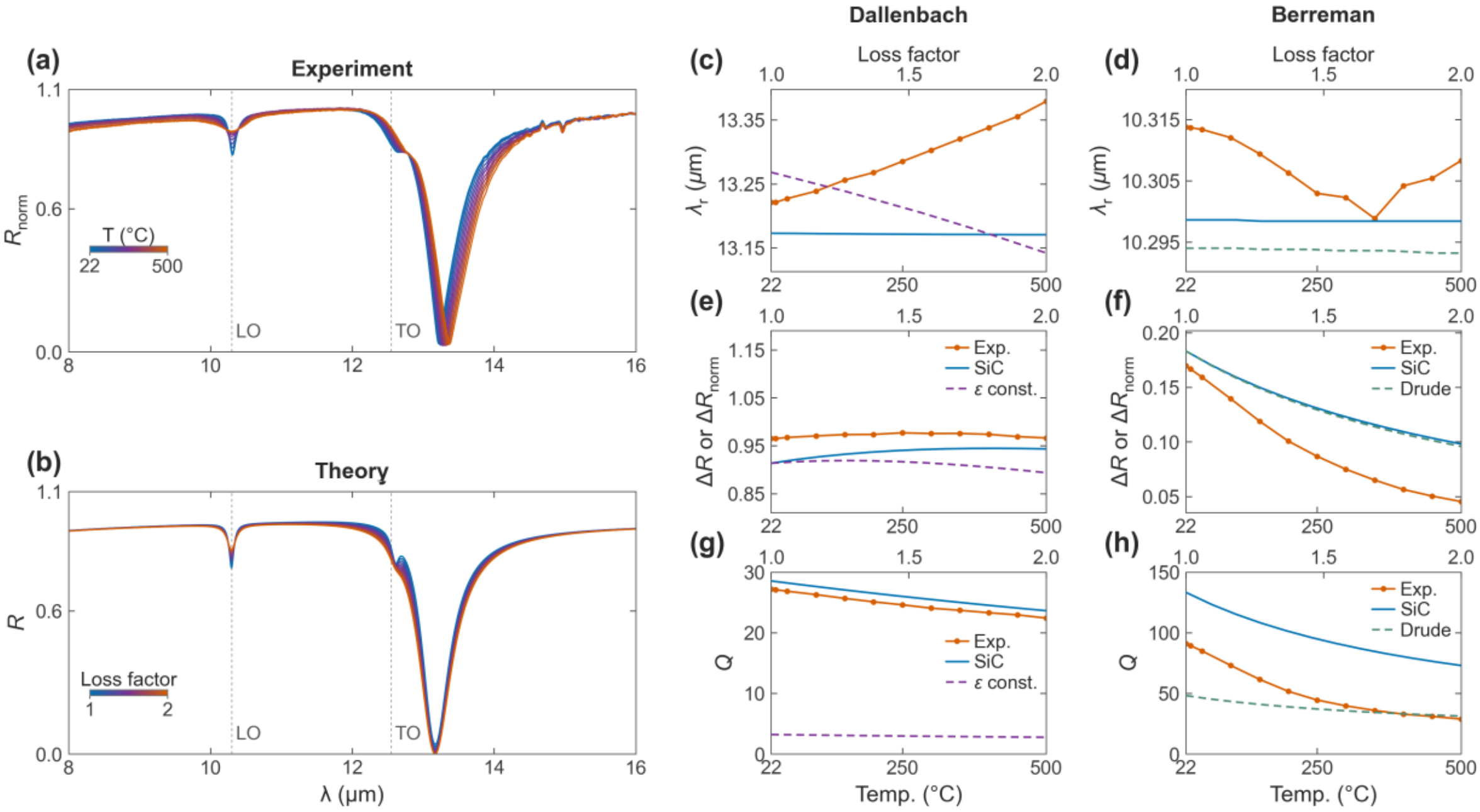

**Figure 4. Thermal response of the Dallenbach and Berreman resonances.** (a) Measured $R_{\mathbf{norm}}$ of a 500 nm SiC film on Al from 22 to 500 °C. (b) Calculated absolute reflectance R at 14° for loss factors from 1 to 2, as described in the main text and Supporting Information. Vertical guides mark the LO and TO phonon wavelengths. (c,d) Resonance wavelength $\lambda_{\mathbf{r}}$, (e,f) dip depth, and (g,h) frequency-domain quality factor Q. The Dallenbach (left) and Berreman (right) metrics also include non-dispersive SiC and SiC modeled as a Drude material, respectively. Dip depth is the background minus the minimum, expressed as $\Delta R_{\mathbf{norm}}$ for experiment and $\Delta R$ for theory. In (e,f), each control is scaled to match the corresponding dispersive SiC dip depth at $s = 1$ (Methods). The bottom axes give experimental temperature and the top axes give the independent model loss factor $s = \gamma/\gamma_0$. The experimental Berreman centers in (d) come from a local quadratic fit.

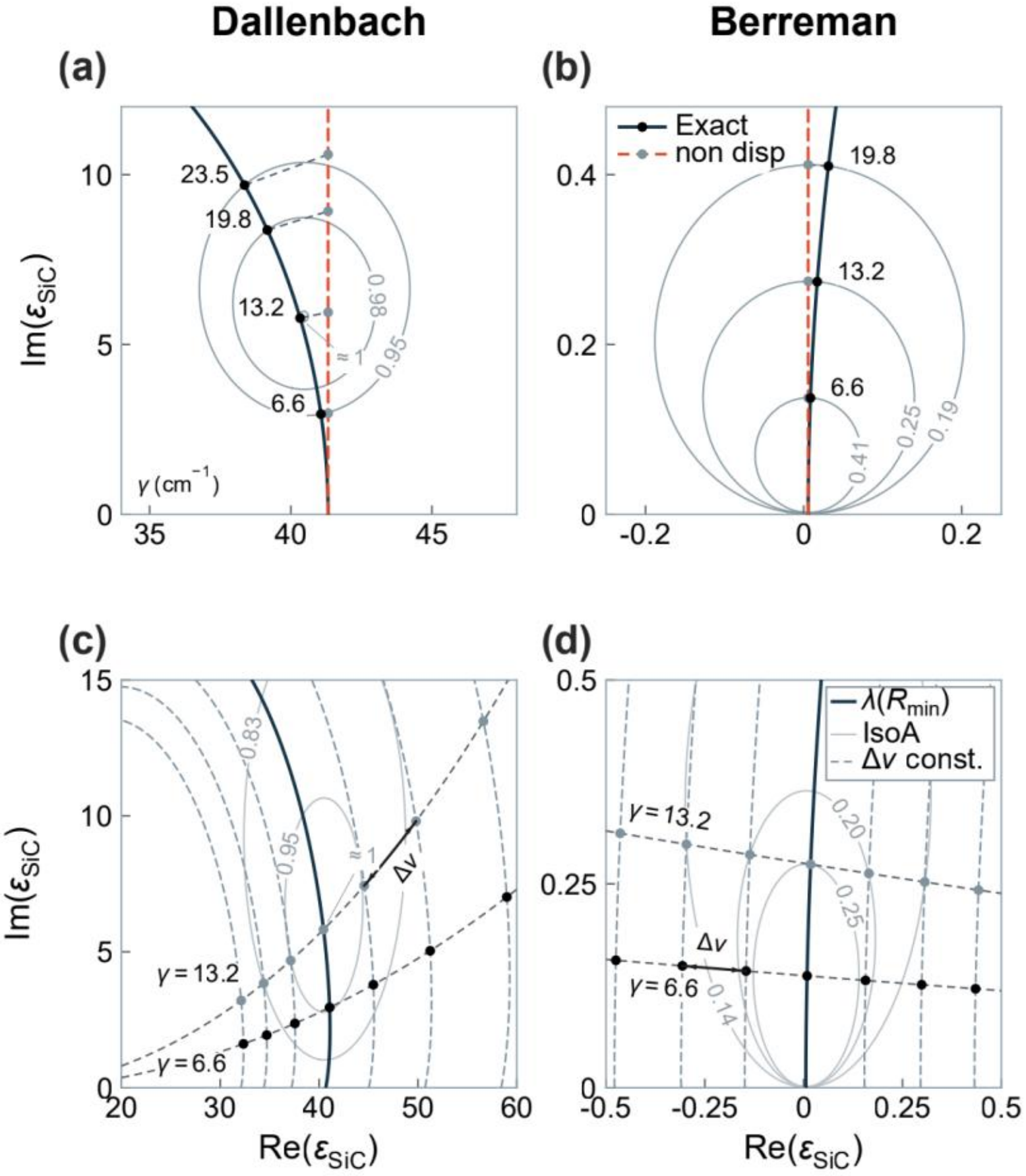

**Figure 5. Damping trajectories in the complex permittivity plane. Dallenbach** (a,c) and **Berreman** (b,d) modes of a 500 nm SiC film on Al for TM illumination at 14°. (a,b) At fixed reference wavelengths, dark solid curves show the full Lorentz response and dashed red lines its first-order expansion in damping. Black and gray markers pair the two responses at $\gamma = 6.6$, 13.2 and 19.8 $cm^{-1}$ (also 23.5 $cm^{-1}$ in (a)). (c,d) Dark solid curves trace the SiC permittivity at the moving reflectance minimum, $\lambda(R_{\mathbf{min}})$. Dashed blue-gray curves trace fixed wavenumber offsets from that minimum. Dark dashed guides connect points of equal damping, with black markers at 6.6 $cm^{-1}$ and gray markers at 13.2 $cm^{-1}$. The arrows mark adjacent wavenumber steps $\Delta\nu$ of 4.44 and 3.64 $cm^{-1}$ in (c) and (d), respectively. Pale contours show constant TM absorptance $A = 1 - R$ at each panel’s fixed reference wavelength.